# Focused Electron Beam Induced Deposition of Magnetic 3D Iron Nano-bridges through Dwell Time Simulation Assistance with plasma-based post growth purification

Sameh Okasha[1*], Shriyar Tariq[1], Attila Kákay[2], Ryan Yang[2], Gregor Hlawacek[2], Akhil G. Nair[3], Rafal Dunin-Borkowski[3]

[1]SUPA, School of Physics and Astronomy, University of Glasgow (UoG), Glasgow G12 8QQ, UK.
[2]Institute for Ion Beam Physics and Materials Research, Helmholtz-Zentrum Dresden-Rossendorf (HZDR), Dresden, Germany
[3]Ernst Ruska-Centre for Microscopy and Spectroscopy with Electrons (ER-C), 52425 Jülich, Germany
[*]sameh.okasha@glasgow.ac.uk

## Abstract

Focused electron beam induced deposition (FEBID) enables direct-write fabrication of complex three-dimensional (3D) nanostructures with applications in nanoelectronics, nanophotonics, and energy devices. FEBID of iron (Fe) is attractive for nanomagnetism and spintronics applications but presents unique challenges, including variable precursor dissociation rates and geometry-dependent heat accumulation, which limit growth yield and fidelity. Here, we present a refined calibration and modelling approach for Fe-FEBID using $Fe_2(CO)_9$. Dwell time simulations are quantitatively calibrated with experimental growth profiles to generate a deposition dwell-time map, enabling predictive voxel-level control of growth kinetics. By optimizing the electron beam and gas injection system conditions, and iteratively refining growth model parameters (Gr, K, σ), we achieve ~60 nm resolution, with high-fidelity replication of complex geometries, including the required curvature angles and dimensions. This facilitated reproducible fabrication of intricate Fe 3D structures, including angled bridges for investigating electron holography geometry-dependent magnetic behavior on biasing chips, flower-like nanostructures for studying nanoantenna architectures, and extended span bridges up to 5 µm for interconnected 3D nanoelectronics and spintronics architectures. With the integration of plasma-based post-growth purification, the Fe purity can be increased from as low as 10% to over 80%, while maintaining structural integrity, as confirmed by STEM analysis.

Helium ion microscopy was utilized to remove the chip-membrane. The methodology advances FEBID beyond the more common vertical Fe nanopillar growth, offering a robust route to high-purity ferromagnetic Fe 3D nano-printing with tailored morphology, functionality and purity.

# Introduction

Focused electron-beam induced deposition (FEBID) within the scanning electron microscope (SEM) has become a key method for advancing from 2D to 3D direct-write nanofabrication, mirroring a broader shift in nanotechnology [1–3]. Applications in nanoelectronics[4], nanophotonics[5], and energy systems[6,7] stand to benefit from greener, multifunctional technologies enabled by 3D architectures[8,9]. The wide range of available precursors allows deposition of metallic[10,11], organic, semiconducting, magnetic, and superconducting materials[10,12,13]. While FEBID deposits often contain impurities, high-purity growth can be achieved through new precursor design[14–16], optimized growth conditions[17,18], reactive gas introduction[19,20], and post-deposition purification[21–23].

Fe-based FEBID is of growing interest in the fields of nanomagnetism and spintronics. However, Fe precursors decompose differently under various electron interactions compared to more-commonly used Co precursors, mainly due to heating that occurs during growth, which causes precursor desorption and reduces the growth rate[24–26]. Hence variations in one-dimensional growth rate, morphology, crystallinity, purity, and lateral spread between these FEBID ferromagnetic structures must be accounted for. Precise dwell-time optimization is proposed to limit proximity effects from electron scattering, control thermal and autocatalytic growth, and maintain high spatial resolution tasks that require advanced simulations and experimental validation [27–29].

Here, we refine *the model parameters through Production of a dwell-time map* for controlled FEBID of complex 3D Fe nanostructures, achieving nanometer-scale accuracy by quantitatively calibrating dwell time simulations with experimental growth profiles. This is followed by a subsequent plasma-based purification step that ensures the high purity required for such precise magnetic structures. This approach, visualized in 3D, enables high shape fidelity and sustained growth across multiple intricate magnetic Fe structures through predictive tuning of beam parameters based on target geometry[30] and in high purity.

By controlling the electron-beam energy, deposition kinetics-temperature, and especially voxel-level dwell time, we optimize Fe growth rates window [31] and achieve ~60 nm morphological resolution within the scope of this work experiments. This approach utilizes di-iron nonacarbonyl ($Fe_2(CO)_9$) precursor, to deposit Fe-based nanostructures with enhanced control and precision. Using the $Fe_2(CO)_9$ precursor and FEBID continuum modeling[32–34], we account for beam-induced heating to precisely predict and regulate deposition kinetics, enabling reproducible fabrication of geometrically complex Fe nanostructures.

# Experimental

Our work configuration allows for the deposition of complex 3D architectures directly from stereolithography format of (.STL) files designed in open access software such Openscad that represents the surface geometry of a structure using triangular mesh. 3D computer models of complex structures were transformed into stream files using the open-access code f3ast.[25] Our work is to make use of it to generate stream file and then to add on our code in order to refine the deposition modal parameter after adjusting fea3t setting to reflect our instrument features. The details are as follows:

## -Model-based growth

A general model has been developed to describe the influence of E-beam heating on the deposition process in FEBID[35,36], particularly in the desorption-dominated regime, where precursor desorption becomes the primary factor limiting the growth. Although the FEBID continuum model has been previously applied to materials such as Co and Pt [25], it has not been reported for Fe which has differences in growth behavior and precursor dynamics. In this work, we extended the model’s applicability to Fe by incorporating beam-induced heating effects through the simulations and recalibrating key growth parameters based on experimental data. The deposit model is approximated by a Gaussian distribution as follows[25]:

$$Deposition\ model = Gr * e^{\frac{-r^2}{2\sigma^2}} * e^{-KR_T}, \qquad (1)$$

where: $Gr$ is the vertical growth rate at the center of the beam at base deposition temperature (nm/s) and is primarily determined by differences in gas pressure and precursor chemistry (e.g. Co, Pt, or Fe),

$K$ is the thermal resistance scaling factor (dimensionless) and is mainly responsible for compensating for the heating effect during growth,

$\sigma$ is the standard deviation of the Gaussian Gr distribution, which determines the lateral spread of deposition around the beam center (nm), and $R_T$ is the geometry-dependent factor accounting for total thermal resistance and beam-induced heating effects[37,38] (dimensionless). The deposition model on the left-hand side of the equation predicts the e-beam dwell time required for growth of the structure.

The vertical Gr is obtained from empirical measurements, and the growth rate of Fe is approximately found one tenth of magnitude lower than that of Co under comparable deposition conditions, while K and σ are first estimated ab initio from theoretical equations, and then refined using experimental data where found K for Fe is few times higher than that of Co. Increased beam-induced heating shifts the process into an adsorption-dominated regime, as will be discussed later in the context of the dissociation chain-reaction mechanism, causing collapse at heated spots and structural failure. Consequently, each geometry requires parameter refinement based on heat distribution in its specific connections.

**-Plasma-based post growth purification:**

The plasma cleaner is Fischione with a 25% $O_2$/Ar mixture. The system operates at 13.56 MHz with low ion energies ~12 eV. This plasma process is selected to achieve high selectivity for carbon removal. The duration time can be optimized depending on the required metal%, as shown in Fig (7), and may vary from one system or structure to another.

**-Electron holography characterization:**

Magnetic imaging of the nanostructures was performed using off-axis electron holography in an FEI Titan G2 60-300 HOLO transmission electron microscope[39]. This fourth-generation instrument is specifically designed for investigating electromagnetic fields in materials and features a Lorentz lens for magnetic-field-free imaging, electron biprisms for holographic fringes, and an ultra-wide objective pole-piece gap for in situ experiments. [40]

**- Helium Ion Microscopy (HIM):**

HIM is subtractive process that is used to selectively refine FEBID-fabricated structures at the Ion Beam Centre (IBC), HZDR, Dresden. It was used for high-resolution nanofabrication. Owing to its sub-nanometer probe size, large depth of field, and high surface sensitivity, HIM enables precise modification of nanoscale structures. [41]

**-TetMag Micromagnetic Simulation:**

Micromagnetic simulations were performed using TetMaG (Tetrahedral Micromagnetics)[42], a finite-element simulation package designed for the investigation of magnetic phenomena in complex three-dimensional nanostructures. Unlike finite-difference approaches that discretize a structure using regular cubic cells, TetMaG employs tetrahedral meshes, enabling an accurate representation of curved surfaces, sharp corners, and irregular geometries. This capability makes it particularly suitable for the simulation of FEBID-fabricated nanostructures, where geometric features strongly influence magnetic behavior and domain-wall pinning.

TetMaG solves the Landau–Lifshitz–Gilbert (LLG) equation, which describes the temporal evolution of magnetization under the influence of effective magnetic fields arising from exchange interactions, magnetostatic interactions, anisotropy, and externally applied magnetic fields. In the present work, a high damp parameter ($\alpha = 1.0$) was used to suppress magnetization procession and accelerate convergence toward the minimum-energy state. Consequently, simulations were employed to determine equilibrium magnetic configurations rather than dynamic magnetization processes.

The nanowire geometries were imported as tetrahedral meshes generated using Gmsh and scaled to SI units prior to simulation. The magnetic properties of iron were defined using a saturation magnetization of $Ms = 1.7 \times 10^{6}$ A $m^{-1}$ and an exchange stiffness constant of $A = 2.1 \times 10^{-11}$ J $m^{-1}$. These values are representative of bulk iron at room temperature and provide an appropriate description of the magnetic behavior of the investigated structures. The resulting simulations yielded equilibrium magnetization distributions, domain-wall configurations, and magnetic induction maps, which were subsequently compared with experimental electron holography measurements. This combined experimental–computational approach enabled the identification of stable magnetic states and provided insight into the influence of nanowire geometry on domain-wall structure and pinning behavior.

## Results and discussion:

Successful nanoscale printing of complex Fe geometries requires two steps:

1. Optimization of the growth environment and conditions.

Optimization of the growth environment and deposition conditions is achieved by adjusting the SEM and gas injection system (GIS) settings to consistently overcome adsorption-rate limitations. Changes in SEM voltage (V), current (A), and GIS setup parameters, such as precursor- temperature (°C), pressure, or gas flux directly affect the calculated model parameters for FEBID. E-beam settings control precursor dissociation efficiency, while substrate properties influence adsorption, diffusion, and the accumulation of surface charge. Fig. 1(a) outlines the FEBID process for $Fe_2(CO)_9$ at $10^{-7}$ mbar, detailing the calibration and optimization results for Fe growth dynamics as described in the subsequent section. 15 vertical nanowires (NWs), as a calibration array, were fabricated to investigate SEM and GIS influences, and single-pixel-length (SPL) deposits were used to measure beam-center growth rates over varying deposition times, revealing multi-fold rate improvements before reaching a maximum as shown in Fig.1(b)(c) and further in supplementary information Fig.3(a). Statistical analysis of NW profiles provides initial model parameter values, influenced by local gas dynamics (flux, temperature) and substrate conductivity as shown in supplementary information Fig. (2-5). Figure 1(b) presents an SEM image of an array of nanowires deposited on a Si-substrate surface coated with Pt as shown in supplementary information Fig.5(a), revealing variations in growth height and width as a function of deposition time interval from (1-150 s), with widths of 53–83 nm. This effect is modeled using an exponential temperature dependence for desorption as explained by the molecular flux equations (4) [43] and the Clausius–Clapeyron equation (5) [44], which are discussed later in the manuscript. The analytical graph in Fig. 1(c) quantifies *Gr* of the nanowires by plotting deposit height against deposition time. The precursor flux, e-beam energy and focus were optimized to provide a linear *Gr* of Fe resulting in stable and consistent deposition conditions. Figure 1(d) shows the variation in lateral growth characteristics under different deposition conditions such as V, I, magnification and resolution. The data reveal systematic changes in the lateral growth distribution of $\sigma$ as a function of these parameters. Statistical analysis of these data is used to obtain an initial mathematical estimate of $\sigma$ under the deposition conditions that yield the highest Gr. The estimated value serves only as a starting point and is subsequently refined during the model-refining process described later in the manuscript according to the required structure. The $\sigma$ versus deposition time describes the precision of lateral growth as Gaussian function[13] as follows:

$$f(r) = \frac{I_p/e_0}{2\pi\sigma^2} e^{\frac{-r^2}{2\sigma^2}}, \qquad (2)$$

Where: $f(r)$ is expressed in electrons per unit area and time, $I_p$ is the beam current, and $e_0$ is the elementary charge. The equation describes the spatial distribution of the electron flux as a function of radial distance from the beam center. In the context of deposition, this electron distribution is reflected in the lateral growth profile of the deposited structure, which can be experimentally characterized as a function of deposition time. $\sigma$ corresponds to the standard deviation of the Gaussian beam profile and can directly represent the standard deviation of the grown widths in the calibration array [13,45,46]. Figure 1(d) shows the resulting deposited width grown from the effective beam-width profile. While $\sigma$ describes the lateral distribution of the deposition width and influences the required dwell time, beam focus plays an a role in determining the resulting deposition width, as discussed in Supplementary Fig. 5. Although FEBID appears continuous during growth, the deposition process is implemented through discrete dwell points defined by a pattern file[47]. The beam moves sequentially between these points rather than following a continuous trajectory.

K-equation from reference [25] was arranged to allow numerical iterative estimation of the thermal dissipation factor $K$:

$$K = \frac{w}{L(t)} * log(\frac{K.Gr.t}{w} + 1), \qquad (3)$$

where: $L$ is the length of NW, w is its width, $t$ is the dwell time, $Gr$ is the calculated growth rate.

Higher $K$ implies reduced heat dissipation, affecting NW stability. Width vs. dwell time shown in Fig. 1d quantifies the precision of the lateral growth where lower $\sigma$ indicates more uniform widths. High magnification and optimal focus improve vertical and lateral growth, producing taller, thinner NWs with better edge definition. The supplementary information (S2–S5) details e-beam energy optimization, magnification effects, and temperature-dependent dissociation mechanisms. The best results for Gr of Fe as shown in the comparative optimization Fig.1 (c) were achieved at 20 kV, 340 pA, $Fe_2(CO)_9$ at GIS-temperature 37 °C, and $10^{-7}$ mbar to be 0.6–1.5 µm/min. As every experimental system is different, the optimization of Fe was focused on maximizing Gr as it found to be approximately one-tenth of that reported for Co under comparable conditions. Therefore, in this work, Gr serves both as an experimental growth-optimization metric and as a deposition model parameter.

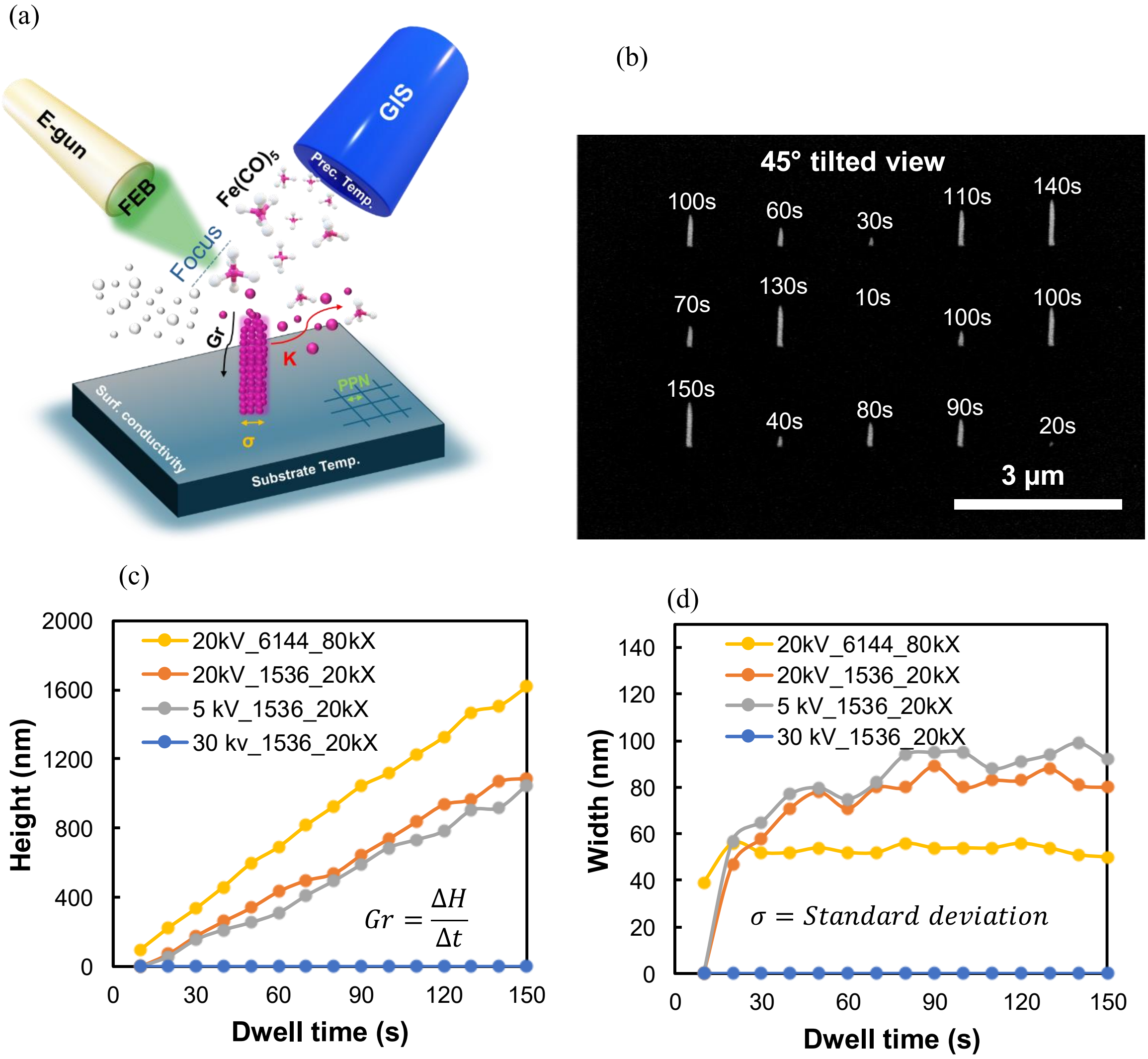

**Fig.1. Schematic illustration and analysis of the FEBID process** using the precursor gas $Fe_2(CO)_9$, with chamber pressure of $10^{-7}$ mbar. (a) Schematic overview of single NW growth process, detailing the determination of model parameters including E-beam settings (V, A), precursor gas dynamics, and substrate properties. (b) SEM image array of nanowires deposited on a Si-substrate at 20kV/0.34 nA, showcasing varying growth lengths and widths as a function of deposition time. (c) Analytical graph of nanowire height versus deposition time, the slope of which defines the Gr of the nanowires, while the four-digit numbers in the legend represent the SEM imaging resolutions during the deposition. (d) Analytical graph showing time-dependent width under different deposition conditions can determine $\sigma$, one of the model parameters, as the standard deviation representing lateral growth precision. Meanwhile, $K$, indicating heat dissipation characteristics as a function of nanowire length and width, can be calculated from Eq. (3).

## 2. Refinement of the model-based growth parameters

The Gaussian growth model uses $Gr$, $K$, and $\sigma$ parameters which are extracted from vertical deposits. Figure 2 presents a 3D graph of deposition dwell time used to refine model parameters for angled NW nanostructures, incorporating the variable of deposition angle, as shown in Fig. 2(a). The model simulation in Fig. 2(b) further explores the dwell time requirements for different deposition angles (ϴ) ranging from 5° to 45° and the nanowire length ($L$), ranging from 1 to 5 µm. The results show that the deposition angle significantly influences the dwell time calculated by the model equation, where steeper angles result in shorter dwell times. The SEM image of Fig. 2(c) presents an upside-down V-shaped Fe structure with a deposition angle of ϴ = 30°. The associated 3D graph of Fig. 2(d) demonstrates the relationship between deposition model parameters and structural geometry through refinement of deposition dwell time. The (1) path represents increasing σ to ensure lateral pixel growth, (2) path represents decreasing $Gr$, which is necessary for creating angles, and (3) path represents decreasing $K$ when heat dissipation is not required. Refining the model parameters depends on the type and the specific spot where improvement is required. K refers to the area of the heated spot, σ is based on pixels (rather than the heated spot), while Gr applies to the entire structure. The variables requiring change, higher or lower, depend also on the type of effect each variable has upon the deposition quantities. The simulation results align well with the experimental data as they use the same generated stream file, validating the accuracy of the model. By navigating precisely through the 3D graph of the dwell time simulation, the model parameters can be refined and enhanced to more accurate values that align with the Fe precursors growth, thereby enabling 3D printing via FEBID as new approach that was for Fe 3D FEBID.

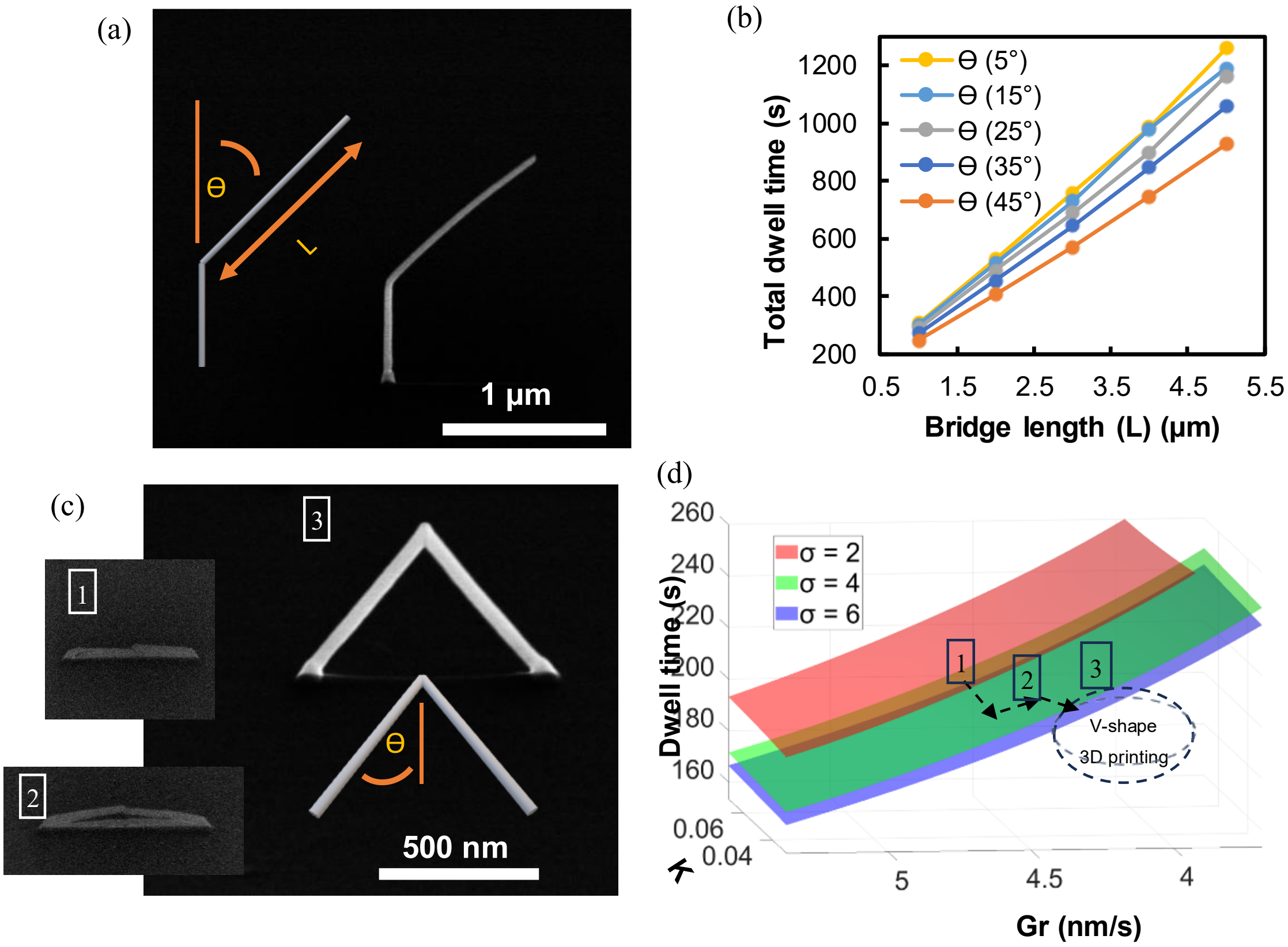

**Figure 2. Refined calibration process for advancing 3D nano printing of Fe-angled bridge structures using FEBID.** E-beam: 20 kV, 340 pA, precursor is $Fe_2(CO)_9$ preheated at 37 °C, and base pressure: $10^{-7}$ mbar. (a) Relationship between deposition angle Ɵ (5-45°) and nanowire bridge length L (1-5 µm) with respect to the model-calculated dwell time. (b) Model simulation of dwell time for different angles and lengths, based on simulated model used. (c) SEM image of an upside-down V-shaped Fe structure with Ɵ= 30° angle. (d) 3D graph showing the influence of model parameters Gr (nm/s), K (dimensionless), and σ (nm) on the total dwell time, where the path (1) corresponds to increasing σ, (2) to decreasing Gr, and (3) to decreasing K. This optimization is crucial for achieving a successful V-shaped deposition with sharp edges as designed.

The SEM images in Fig. 3 further demonstrate successful 3D nanoprinting of well-defined, free-standing Fe structures with controlled deposition and intricate formation. The consistent morphology and structural integrity across these examples confirm the reliability of the refined approach, paving the way for exploring more complex 3D geometries with tailored functionalities.

Figure 4 presents the 3D nano printing of a complex Fe flower-like nanostructure with refined model parameters and an extended calibration method. The flower-like nanostructure itself represents wireframe-like N-pods, which are important for investigation of geometry-related magnetic properties.[48] Figure 4(a) shows a finite element simulation of the thermal resistance distribution across the flower-like nanostructure, with a color scale indicating heating resistance values.35 The simulation reveals localized variations in thermal resistance, where regions with higher thermal resistance (and hence K value), are prone to heat accumulation, which can affect the growth dynamics and structural integrity of the flower structure. The dwell time map in Fig. 4(b), generated from the stream file, illustrates the e-beam exposure duration at each point of the structure. The color scale represents dwell time in milliseconds (ms), highlighting regions that require longer deposition times due to their complex geometry or higher material accumulation. This 3D map provides a visual representation of the time-resolved deposition process, enabling precise control over the fabrication of intricate features.

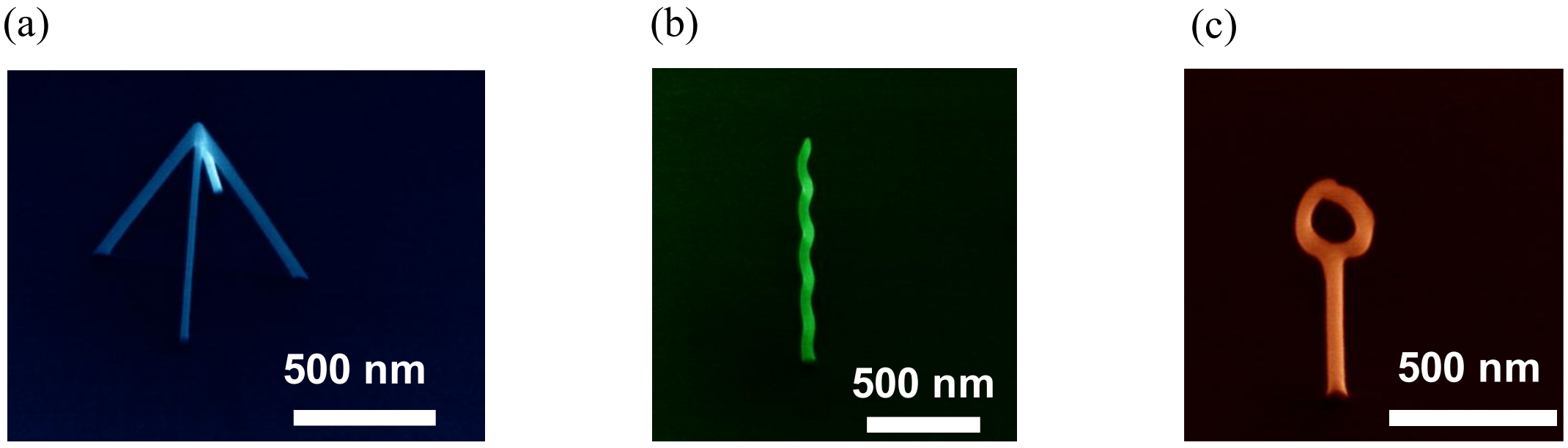

**Figure 3. SEM images of various Fe structures in false color** fabricated by FEBID using a 3D Nano printing refined model (inset). (a) Tetrapod, (b) spiral, and (c) ring. All growth conditions are the same as those used in the calibration process.

Figure 4(c) presents a 3D parameter space graph illustrating how the simulated total dwell time is influenced by key parameters Gr, K, $\sigma$, and how this helps navigate the refinement of necessary values for printing the 3D structure. The graph explains the interplay between these parameters and their collective impact on the optimized dwell time required to deposit the structure successfully and for achieving sharp edges and consistent geometries. The navigation method for the 3D graph follows the same approach explained in Figure 2(d) in a similar way in figure 2(d). The 3D spot indicated in the graph represents an approximation of a regime set that ensures successful deposition with sharp edges, as designed. This graphic navigation process is dependent on the geometry of complex nanostructures, and it is essential for achieving high-fidelity. The SEM image in Fig. 4(d)-(e) showcases the final flower-like nanostructure, which exhibits sharp edges and well-defined features, demonstrating the effectiveness of the refined model parameters through the extended calibration method. The top view further emphasizes the intricate details and uniformity achieved during deposition. It is noted that the thicker bottom could be caused by mechanical stress or carbon further building up during the growth. The results highlight the successful fabrication of a complex 3D nanostructure, supported by simulations and parameter optimization, demonstrating the potential of FEBID for Fe 3D nano printing fabrication. Each path in Figure 4(c) has been characterized individually in comparison to the model shown in Figure 4(a) (b). The trail paths of (1) and (2) are similar to the upside-down V-shaped path in Fig. 2(c).

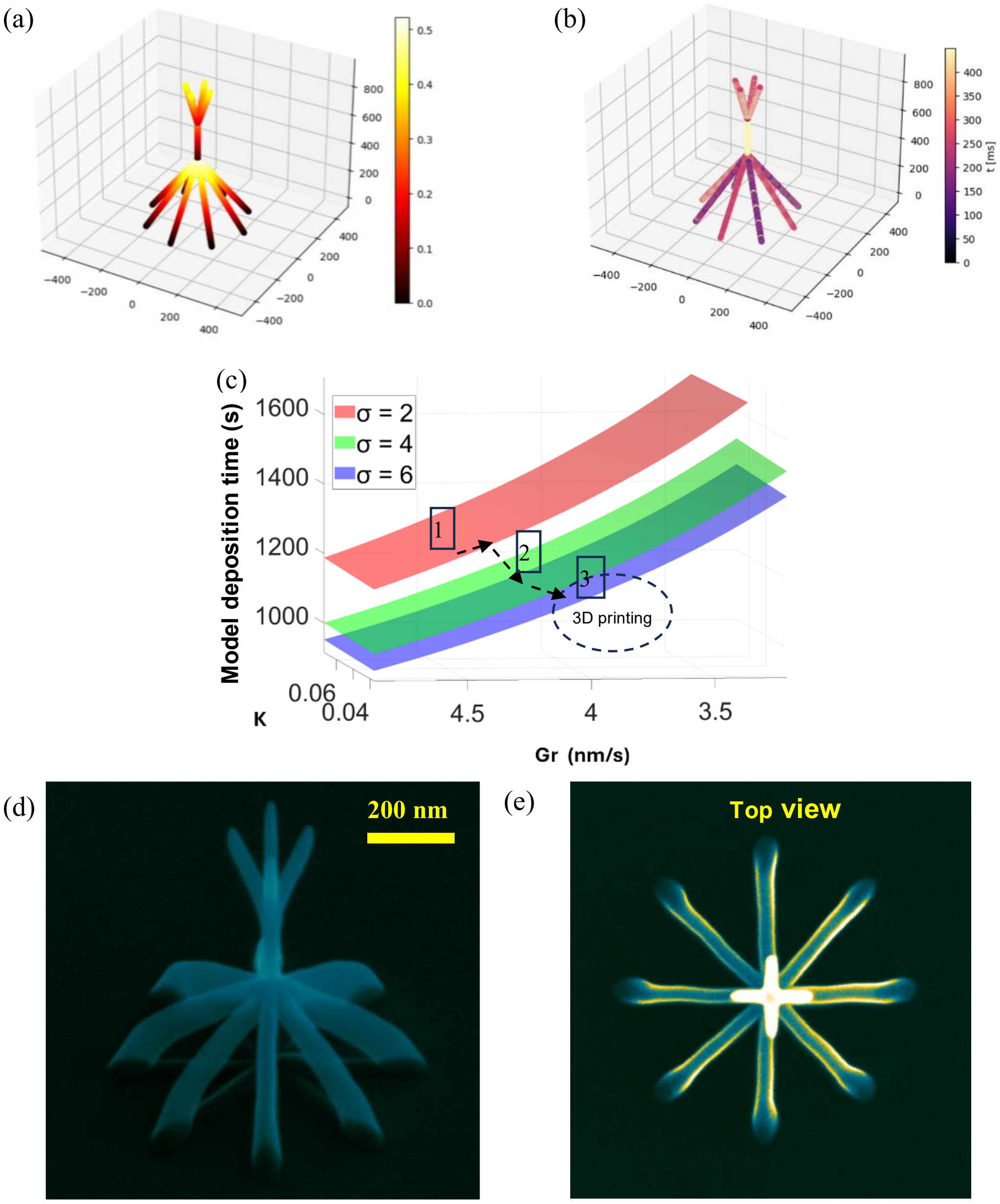

**Figure 4. 3D nano printing demonstration of another complex flower-like nanostructure geometry using FEBID with optimized model parameters** with extended calibration method. E-beam: 20 keV, 340 pA, precursor is $Fe_2(CO)_9$ preheated at 37 °C, and base pressure: $10^{-7}$ mbar. (a) Finite element simulation of the thermal resistance distribution across the structure, with color scale indicating relative resistance values. (b) Dwell time map generated from the stream file, showing the electron beam exposure duration at each point of the structure. Color scale represents relative dwell times, highlighting regions requiring longer deposition periods. (c) 3D parameter space graph illustrates the influence of Gr, $K$, and σ on the Model deposition time for achieving successful deposition of designed structure, (d) SEM image of the deposited structure, and (e)top view of deposited structure.

Figure 4 demonstrates a refinement in extending FEBID towards 3D nanoprinting of complex Fe structures. While F3ast simulations have proven highly effective and reliable for a wide range of precursors and geometries, deviations can occur due to intrinsic experimental factors such as beam stability and day-to-day variations. These effects are not limitations of the code itself, but rather inherent to the experimental environment.

Although sigma determination reported for Co and Pt [25]could be implemented for Fe, in this context, the present work integrates additional modelling considerations to refine the predictive accuracy for Fe-based complex 3D geometries. This approach enables higher fidelity, reliability, and predictability for critical designs, geometrically complex structures, of more challenging material such as Fe to grow more than vertical free-standing Fe nanopillars [49–52].

Figure 5 demonstrates the successful 3D nano printing of a 5 μm long bridge structure as the maximum range of the field of view can be reach at a magnification of ×20000. This successful fabrication of long bridge structures is crucial, particularly for applications requiring interconnected nanostructures in nanoelectronics, nanophotonics, and spintronics. The finite element simulation in Fig. 5(a) reveals the, K, distribution along the bridge structure, with a color scale indicating relative resistance values. The simulation shows localized variations in thermal resistance, which influence heat dissipation during deposition. Regions with higher resistance are prone to heat accumulation, potentially affecting growth dynamics and structural integrity which will require to increase K value. This simulation is critical for optimizing the deposition process by adjusting the K parameter to avoid undesired growth failures that could occur at heated spots. A strict comparison between the model and the deposited structure shown repetitive breakages and structural collapses at the midpoint of the bridge, highlighting the challenges of fabricating such an unsupported long geometry. By increasing the K value, as illustrated in the 3D graph in Fig. 5(d), the breakage point was progressively shifted until the bridge was successfully printed without collapse. It has been concluded that a longer bridge of 5µm as shown in Fig (5) generates more heat, requiring a significant increase in the K to minimize thermally induced defects that could lead to structural collapse. The longer bridge requires a higher K value compared to the shorter bridge of 1µm as previously shown in figure 2(a), clearly indicating that the model parameters are uniquely tailored to the physical geometry of each structure, even for bridges of the same type but different lengths. Figure 5(b) presents a dwell time map generated from the stream file for 5µm bridge. The SEM image in Fig. 5(c) displays two deposited bridges with lengths of 1 µm and 5 µm, both fabricated at a deposition angle of $\Theta = 35°$. The bridges exhibit consistent widths and sharp edges, demonstrating the effectiveness of the navigating model parameters and extended calibration methods. The 3D parameter space graph in Fig. 5(d) illustrates the influence of key parameters Gr, K, σ, on the growth time that was and the longest bridge. The graph highlights the navigation between these parameters and their collective impact on the deposition process. The optimized parameter set ensures the successful deposition of long bridge structures with high fidelity to the design. The results presented in Fig. 5 underscore the capability of FEBID to fabricate long and complex nanostructures with high precision and reproducibility. While Fe presents greater challenges in FEBID due to its low precursor dissociation energy and narrow process window, Co precursors typically exhibit more favorable decomposition behavior and higher growth stability. This contrast reinforces the effectiveness of our approach, as it succeeded even under the more restrictive conditions required for Fe. The results further demonstrate its applicability to a broader range of materials, highlighting its versatility in fabricating nanostructures with precise control over geometry and material properties.

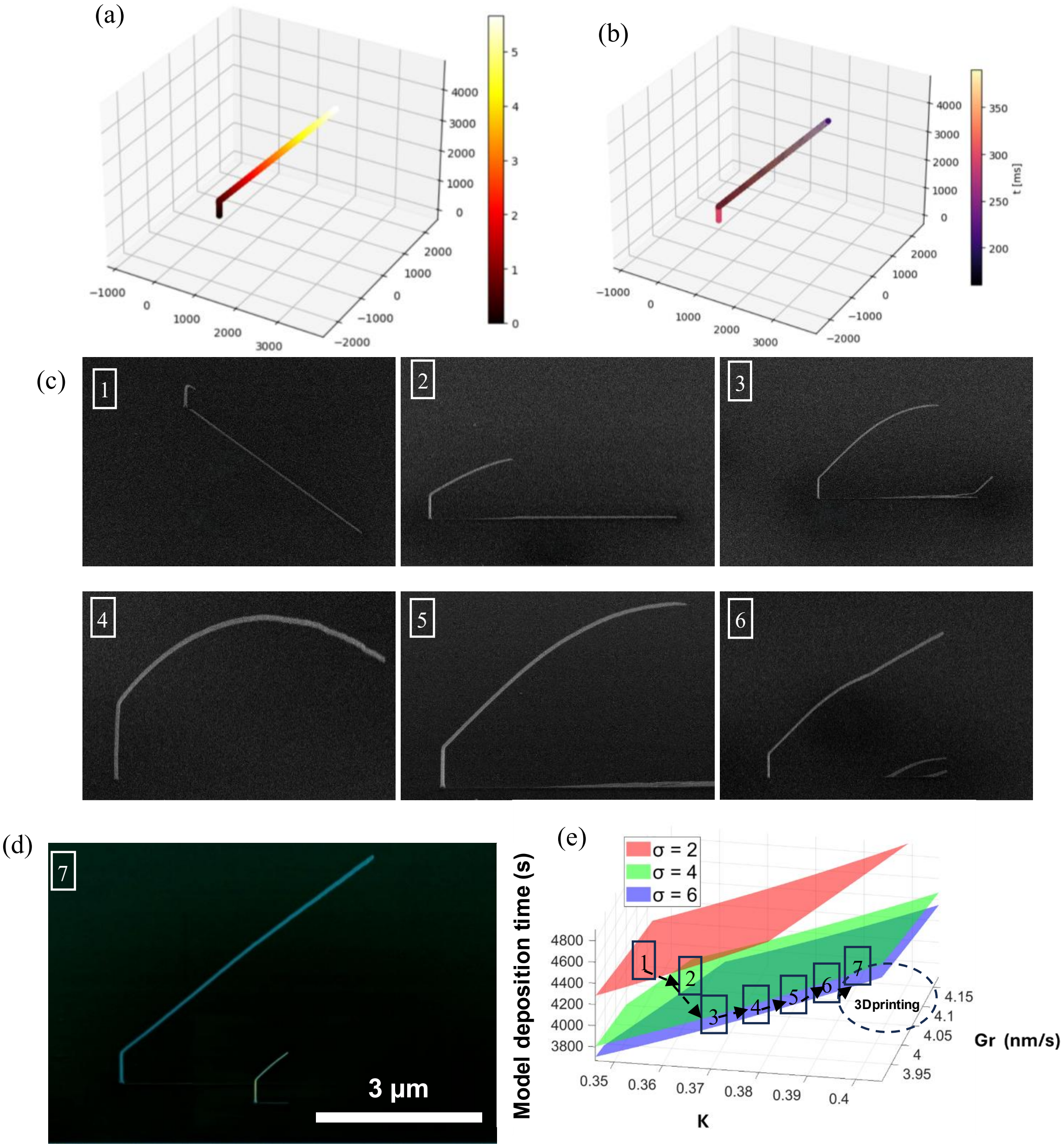

**Figure 5. 3D nano printing demonstration of a 5 µm long bridge structure using FEBID with optimized model parameters** with extended calibration method. (a) Finite element simulation of the thermal resistance distribution along the bridge structure, with color scale indicating relative resistance values. (b) Dwell time map generated from the stream file, showing the electron beam exposure duration at each point of the structure. Color scale represents relative dwell times, highlighting regions requiring longer deposition periods. (c) The attempts follow the dwell time simulation path. (d) SEM image of the deposited two bridges, 1 and 5 ums with $\Theta = 35°$ angle. Scale bar: 3 µm, and (e) Dwell time simulation in 3D space graph illustrating the influence of Gr, K, $\sigma$ to the total dwell time.

To demonstrate the capability of our new approach of Fe-FEBID process for fabricating application-relevant geometries, a series of free-standing curved nanowire structures were deposited directly onto a microfabricated chip platform as shown in Fig.6. The structures exhibit reproducible control over curvature, and positioning while maintaining mechanical stability throughout the growth process. Such geometries extend beyond conventional vertical nano pillars and illustrate the potential of the approach for the fabrication of tailored 3D horizontal bridges. These structures are particularly attractive for investigating geometry-dependent magnetic behavior, localized current-induced heating, and strain effects, as well as for integration into future nanoelectronic and nanophotonic device concepts.

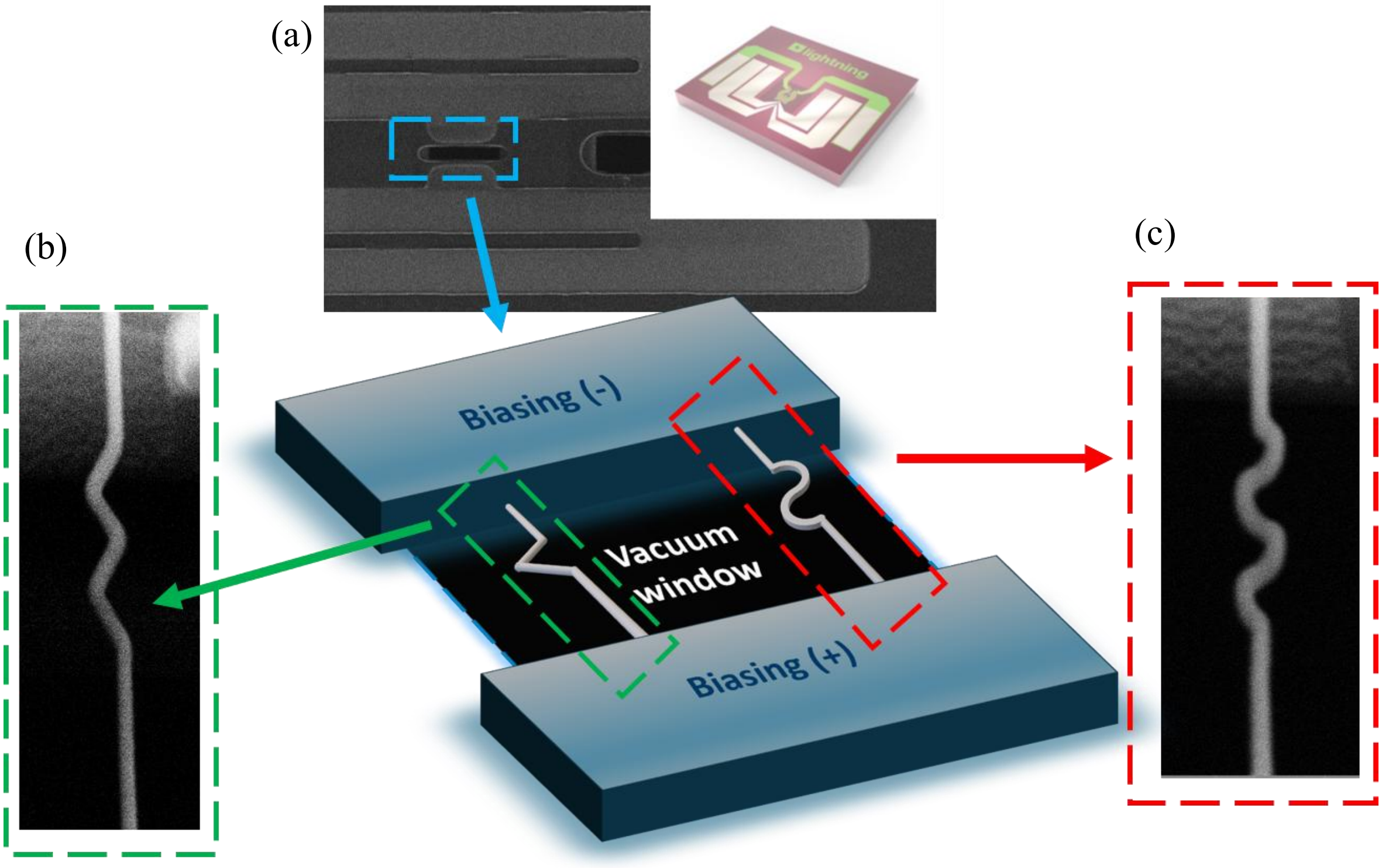

**Figure 6. Demonstration of 3D nano-printing of 5 µm long Fe bridges with different geometries**: (a) fabrication on a DENS-MEMS biasing chip, (b) sharp-cornered zigzag bridges, and (c) curved bridges, illustrating the capability for application-oriented free-standing 3D nanoarchitectures.

The selected area electron diffraction (SAED) pattern and chemical composition analysis through Electron energy loss spectroscopy (EELS) of the Fe-grown NW structures were further analyzed using aberration-corrected TEM to determine their chemical composition as shown Fig (7). The images provide detailed insights into the nanowire’s structure such as purity and crystallinity, beginning with a TEM image of a single nanowire in panel (a), followed by the SAED pattern in panel (b) that showed polycrystal of Fe (110), and (211) planes[53]. Polycrystalline structure can be transformed into a single crystal through post-annealing at high temperatures[54] should single crystal structures be required. Panel (c) displays a dark field (ADF) image with intense contrast at the center of the nanowire, emphasizing the core structure. while Fig 8. represents the plasma-based purification process. Dens-chip with membrane was used to evaluate the impact Plasma-based purification on the printed structures, and to protect the bridges from the E-doe damage of EELS. In Fig 8. (e), EELS analysis is provided, showing a spectrum image and a composite map of Fe, O, and C elements. The images of Fig8. (b) illustrate a high intense core that a transmission effect of the presence of a high purity of Fe core surrounded by a pure carbon shell, which serves as a protective layer, effectively preventing oxidation and maintaining the integrity of the Fe-NW structure. As-deposited Fe in one of the complex structures shows a chemical composition of approximately 10% Fe, 90% C, and almost no O. After plasma cleaning ($O_2$/Ar mixture) for 21 minutes, the overall Fe purity of the structure increased to around 80%, as the carbon shell was gradually degraded to 9% C and 11% O, as shown in Fig. 7(e). These results explain the complex composition and protective features of the FEBID-grown nanowires. If the outer carbon shell needs to be removed, leaving only the internal iron core, an additional purification step can be performed, such as introducing reactive gases, such as oxygen[55], post-annealing at higher temperatures [54,56] or using $Ar^+$ plasma at 3 keV [57]. The analysis confirms that the Fe core of the nanowire is unoxidized and polycrystalline with (110), and (211) planes, with a protective carbon (C) shell.

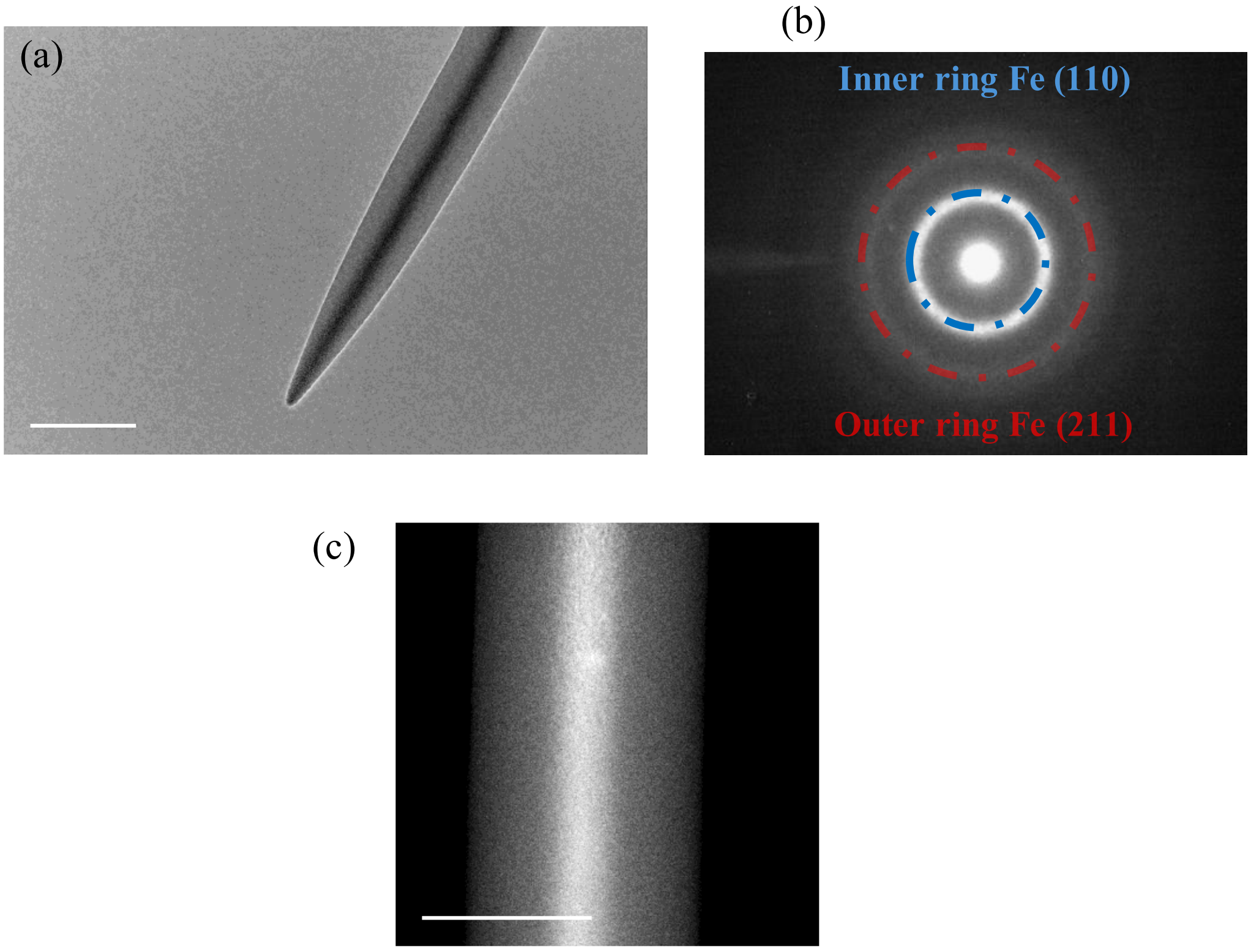

**Figure 7. TEM characterization of Fe-NW 3D structures grown by FEBID.** (a) TEM image of a single nanowire, (b) SAED pattern showing the Fe (110), (211) planes, (c) DF image showing intense contrast at the Fe-core of the nanowire.

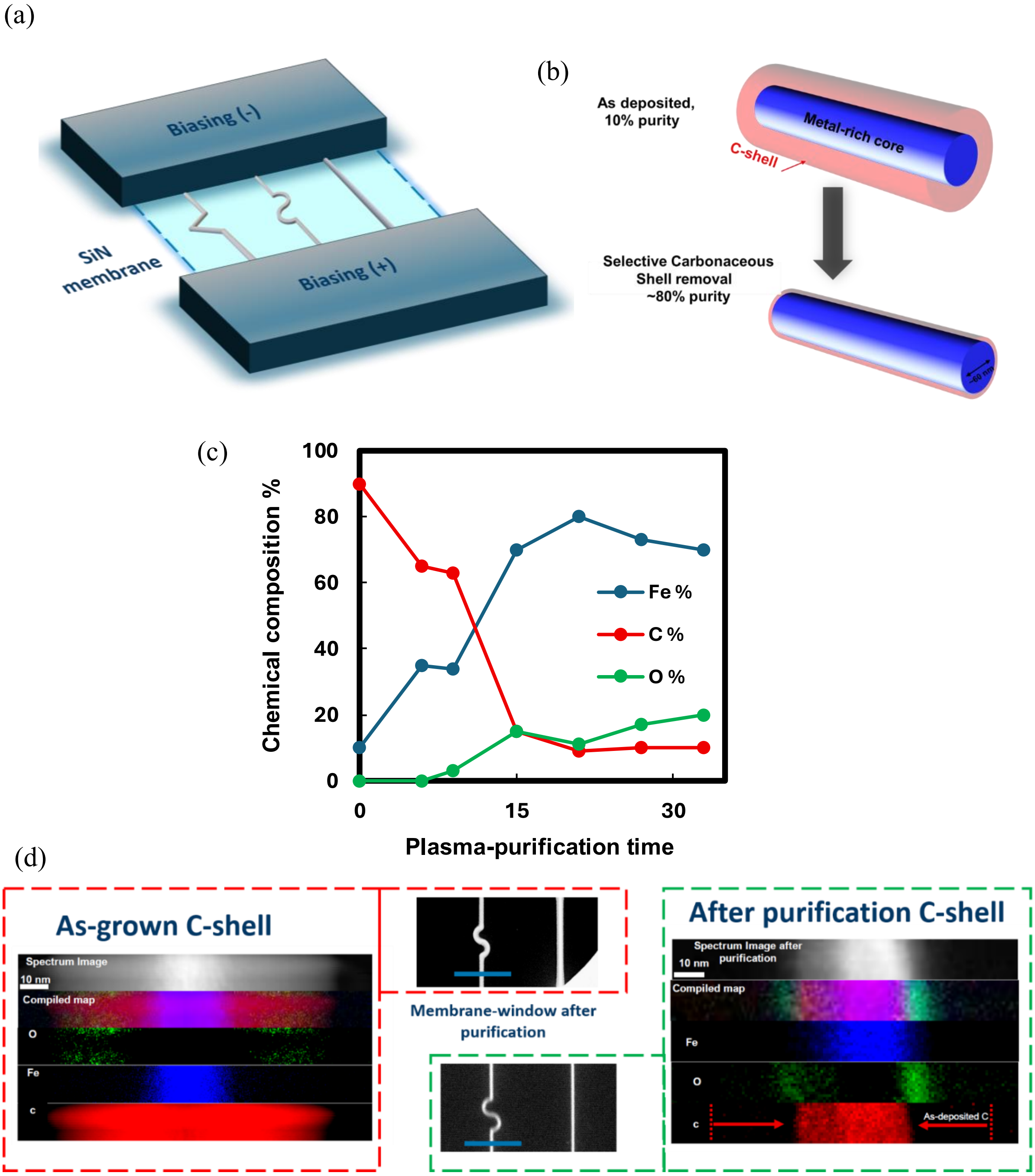

Figure 8. Plasma-based postgrowth purification, (a) the membrane chip for plasma testing, (b) illustration of C-shell removal, (c) plasma purification time and (d) EELS analysis consisting of a spectrum image and a composite map of elements Fe, O, and C. The dot lines represent as deposited C-Shell. The results indicate the presence of a carbon shell surrounding the Fe core, which acts as a protective layer to prevent oxidation.

Understanding the thermodynamics of $Fe_2(CO)_9$ decomposition is essential for optimizing FEBID processes and ensuring efficient material deposition. The dissociation reaction of $Fe_2(CO)_9$ is endothermic with a positive enthalpy change indicating that the reaction absorbs heat, meaning it requires a thermal energy input to proceed[58,59]. This energy is provided mainly by the electron beam in the case of FEBID[60], still, it would require an assist by thermal heating to enable further the precursor dissociation and getting reasonable enough Gr for 3D printing[57]. The dissociation chain reaction mechanism[57,60–62] can be described from literature as follow:

1. Initial e-Induced Decomposition:

   $Fe_2(CO)_9 \rightarrow Fe_2(CO)_8 + CO$

   $Fe_2(CO)_9 \rightarrow Fe\ (CO)_4 + Fe\ (CO)_5$

   $Fe_y(CO)_9 \rightarrow Fe_y(CO)_{9-x} + x\ CO$

2. Formation of Partially Decarbonylated Intermediates:

   $Fe\ (CO)_{5-x} \rightarrow Fe\ (CO)y$,

   (where $y < 5-x$) which represents the part of the precursor that doesn’t dissociate.

3. Further Decomposition due to e-beam exposure:

   $Fe\ (CO)_y + e^- \rightarrow Fe + y\ CO + e^-$

4. Side Reactions:

   - Formation of graphitic carbon: $CO \rightarrow C + O$
   - Formation of iron oxide: $Fe + O \rightarrow FeO$

Even at constant ultra-high vacuum, increasing the precursor temperature increases its vapor pressure and therefore its flux to the substrate, leading to higher Gr in FEBID. This is a local effect, independent of the overall chamber pressure according to molecular flux equation[43] as following:

$$F = \frac{P}{\sqrt{2\ MkT}} \tag{4}$$

Where: P is the gas vapor pressure, M is the molecular mass, k is the Boltzmann constant, T is the absolute temperature. This equation indicates that the molecular flux increases with pressure and decreases with the square root of temperature and molecular mass. By citing temperature dependence of vapor pressure by the Clausius-Clapeyron equation[44] :

$$lnP = \frac{-\Delta Hvap}{RT} + C \tag{5}$$

Where: $\Delta H_{vap}$ is the enthalpy of vaporization, R is the gas constant, C is a constant.

This equation indicates that vapor pressure increases exponentially with temperature. As temperature rises, the exponential increase in vapor pressure outweighs the square root increase in the denominator of the flux equation, leading to an overall increase in molecular flux. The negative sign causes the inverse of T in the denominator to appear in the numerator after taking the logarithm. The optimized precursor temperature for $Fe_2(CO)_9$ FEBID has been found to be 37°C as reachable maximum temp. to achieve highest Gr as possible. This finding is one of key contribution of our work, as these deposition conditions significantly enhance the FEBID Gr of Fe enough to enable its nano printing.

From EELS in-depth analysis and from the dissociation reaction mechanism, despite achieving successful Fe growth through the deposition process optimization, impurities are expected due to several interconnected factors. The incomplete decomposition of $Fe_2(CO)_9$ molecules leaves partially decarbonylated intermediates, while secondary side reactions can produce graphitic carbon and oxide materials from the initial CO ligands. The molecular structure of $Fe_2(CO)_9$ itself, which contains carbon and oxygen, contributes to potential impurities if not fully decomposed as shown in our elemental analysis of EELS. Additionally, low-energy secondary electrons generated during FEBID can deposit impurity-rich layers around the main structure[63], which may cause a thicker width at the base of the flower-like structures. Furthermore, the challenge of completely removing all CO ligands from the precursor molecules results in residual carbon and oxygen in the deposited structures. These factors collectively make it difficult to achieve high purity of overall iron structures through FEBID without implementing additional purification step, such as using $Ar^{+}$ plasma at 3 keV [57].

**Electron Holography:**

Magnetic induction maps reconstructed from off-axis electron holography. The phase contours correspond to lines of constant magnetic phase shift, highlighting the domain-wall structure within the nanowires. The colour wheel indicates the direction of the in-plane magnetic induction. Distinct domain-wall configurations are observed in the two wire geometries due to geometry-induced variations in magnetic energy and pinning as shown in Fig. 8. TetMag simulation show transverse-like domain walls are formed with vortex/antivortex Structure. The off-axis electron holography data were processed using DigitalMicrograph and HoloView software to obtain quantitative magnetic induction maps from the recorded electron holograms. Initially, reference corrections were applied to remove phase distortions arising from instrumental aberrations, biprism imperfections, and long-range electrostatic contributions. For magnetic measurements, holograms were acquired under reversal magnetization states to enable separation of the magnetic and electrostatic phase contributions with 70 and -70 °. The holograms were reconstructed in Fourier space by applying a Fast Fourier Transform (FFT). In the Fourier spectrum, the central band corresponds to the conventional intensity image, whereas the two sidebands contain the complex wavefunction information. One sideband was selected using a Fourier mask and shifted to the origin before inverse Fourier transformation. This reconstruction procedure yielded amplitude and phase images representing the electron wave after transmission through the specimen.

The reconstructed phase images were subsequently unwrapped to remove artificial $2\pi$ discontinuities introduced by the phase reconstruction process. To isolate the magnetic contribution, phase images recorded in opposite remanent magnetization states ($+M$ and $-M$) were aligned with sub-pixel precision and combined according to:

$$\varphi_{mag} = [\varphi(+M) - \varphi(-M)] / 2$$

This procedure effectively removes the electrostatic contribution, including thickness and mean inner potential effects, leaving only the magnetic phase shift associated with the projected magnetic induction. To improve the signal-to-noise ratio, a Gaussian smoothing filter was applied to the magnetic phase images while preserving the overall magnetic contrast. The resulting magnetic phase maps were then converted into magnetic induction maps through phase-gradient analysis. Magnetic flux contours were generated from the reconstructed phase images, where each contour represents a constant magnetic phase value and corresponds to a projected magnetic flux enclosed within the specimen. The contour maps, together with colour-coded induction vectors, enabled direct visualization of domain-wall structures, magnetic flux closure patterns, and stray-field distributions within and around the nanowires. This processing workflow provided quantitative measurements of the magnetic induction and domain-wall configurations, allowing direct comparison with micromagnetic simulations and facilitating detailed analysis of geometry-dependent magnetic behavior in the investigated nanostructures.

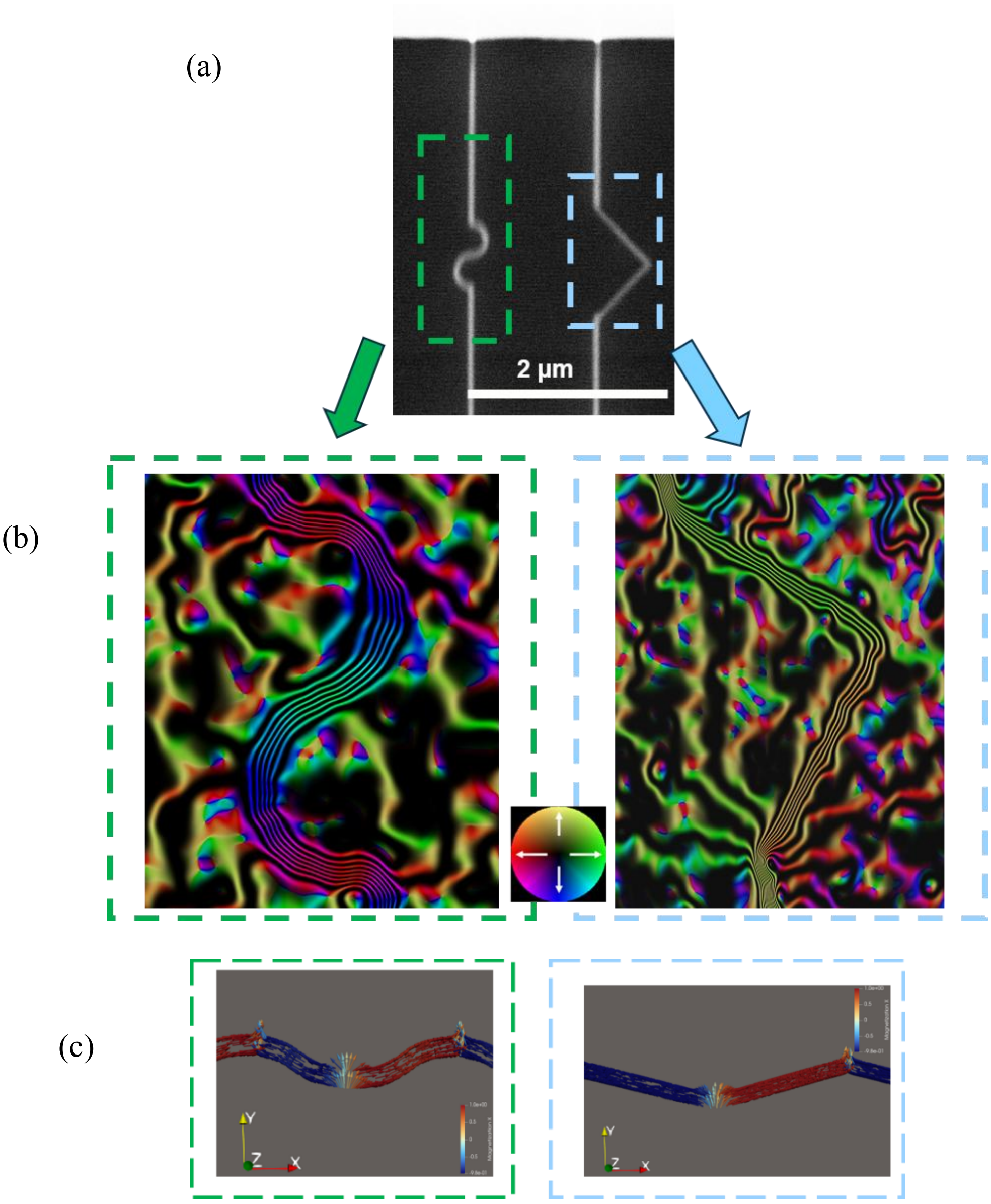

**Figure 8. Electron holography images of nanobridges** containing (a) curvature (left) and an angled section (right), and (b) corresponding off-axis electron holography magnetic induction maps and (c) Tetmag Micromagnetic simulated models of transverse-like DWs are formed with vortex/antivortex Structure. curved-S-like structure and cornered-V-like. Contour lines denote magnetic phase, and colours indicate the direction of the in-plane magnetic induction. Distinct domain-wall configurations are observed for the two geometries.

**Helium ion microscopy (HIM):**

After the nanobridge reach to high purity of ferromagnetic properties, HIM milling was used to remove the supporting membrane around the nanobridges, creating free-standing structures and eliminating possible membrane-induced effects on the magnetic configuration.

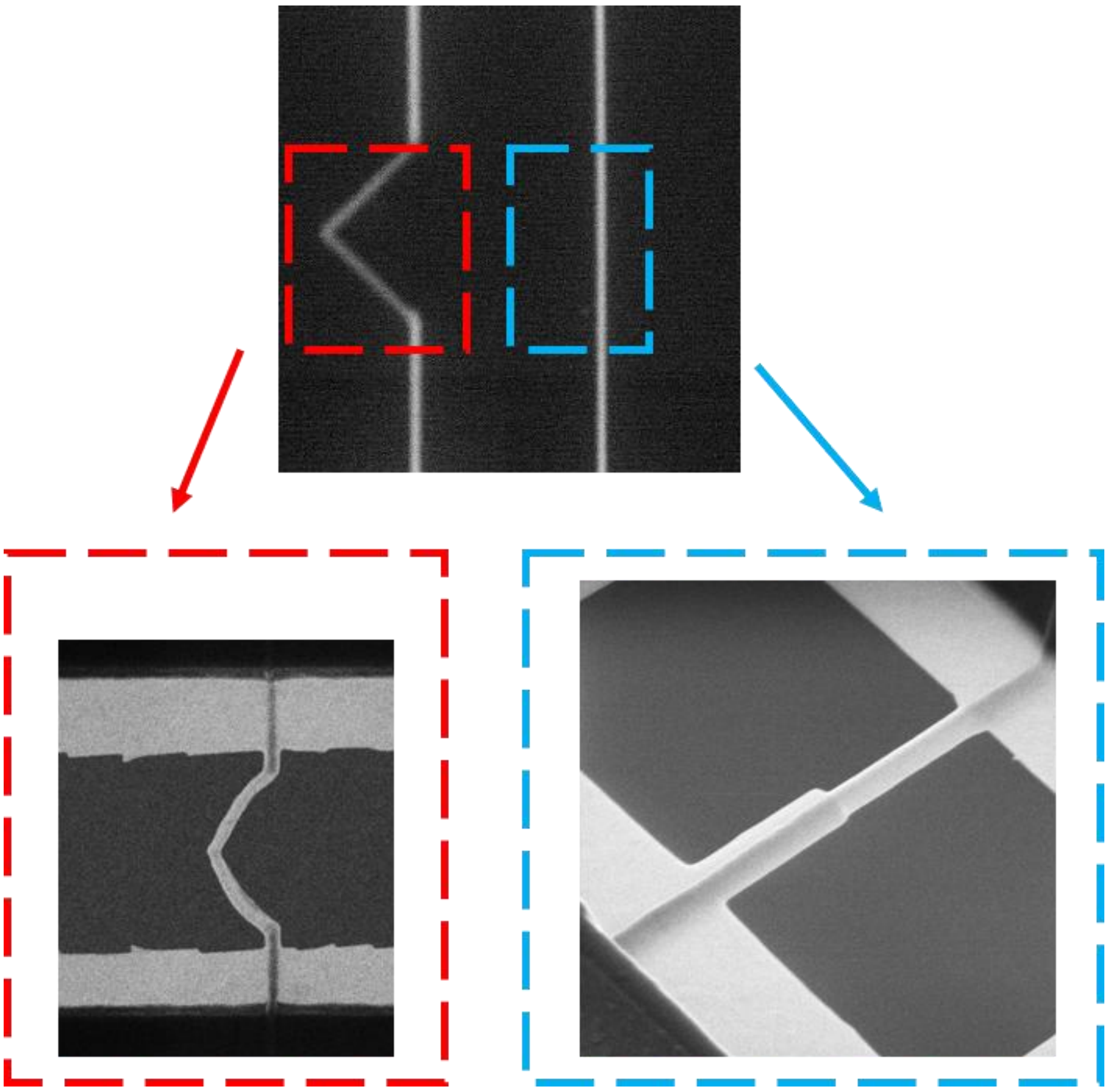

**Figure 9.** HIM images of magnetic nanobridges. (a) STEM image presents overview images of the nanobridge, while (b) show HIM images views of the corner and straight geometries. HIM enables direct visualization of the nanoscale features and demonstrates the high fabrication precision and edge quality of the patterned structures.

## Conclusion:

The series of experiments, simulations, and numerical calculations presented in selected nano complex structures demonstrate a clear advancement in magnetic Fe 3D nanoprinting using FEBID, enabled by the application of refined model parameters through an extended calibration method. The successful fabrication of complex nanostructures, such as long angled bridges and flower-like geometries, demonstrates a breakthrough in the capability of FEBID to achieve high-resolution, high-fidelity 3D nano printing of Fe for the first time, extending the technique beyond simple vertical growth to more intricate and previously unattainable structures. Finite element simulations and dwell time mapping provided critical insights into heat dissipation and electron beam exposure. These insights were used to refine the deposition model parameters, which in turn assisted in overcoming thermally induced failures and enabled uniform growth, as evidenced by the well-formed features of the completed complex structures observed in the SEM images. The 3D parameter space graphs illustrate the interplay between key parameters of the model clearly showing, Gr, K, and $\sigma$ and their influence on the total dwell time, ensuring sharp edges, more consistent widths, and structural integrity tailored to each nanostructure's geometry. The extended calibration method and refined model parameters allow for scalable and reproducible fabrication of nanostructures, from simple nanowires to intricate 3D magnetic architectures, which is crucial for applications in nanoelectronics, photonics, and functional nanomaterials. These findings pave the way for next generation nanodevices and advanced Fe-nanomaterials, showcasing FEBID as a powerful tool for innovative nanofabrication. By integrating simulations, parameter optimization, and precise control, this work provides a robust framework for future developments in nanotechnology.

**Acknowledgements**:

Part of this project was funded by RIANA, through the European Union as part of the Horizon Europe call HORIZON-INFRA-2023-SERV-01 under grant agreement number 101130652. Views and opinions expressed are, however, those of the author(s) only and do not necessarily reflect those of the European Union, and the European Union cannot be held responsible for them. RIANA provided access to the Ernst Ruska-Centre for Microscopy and Spectroscopy with Electrons (ER-C) and the Ion Beam Center (IBC) at Helmholtz-Zentrum Dresden-Rossendorf (HZDR), a member of the Helmholtz Association, where the experiments were carried out. The main author would like to express his sincere gratitude to William Smith, Technical Services Manager at School of Physics & Astronomy, and MCMP group at University of Glasgow UK, and András Kovács, staff member at Ernst Ruska-Centre for Microscopy and Spectroscopy with Electrons (ER-C) Germany, for thier support toward this work in this publication.

## Methods:

**The fabrication of 3D Fe-nanostructures** can be achieved using FEBID, using PFIB Helios 660 NanoLab at the Kelvin Nanocharacterisation Centre of University of Glasgow, combined with a program compatible with computer-aided design (CAD) software. It has maximum image resolutions of (6144*4096) pixels with patterning board 64k pixels. To ensure accurate growth, an array of 15 nanowires with 10s-time interval between each as a calibration set is first grown to determine the growth rate from the iron precursor, $Fe_2(CO)_9$ at various deposition conditions. After determining the model parameters discussed in the figure (1), a stream file is created using a Python script[25], to guide the scanning electron beam during deposition. A second set of calibrations are added that define the parameters of instruments specifications. All these factors work together to define the value and quality of pixel per nanometer (PPN) of each layer of 3D-deposition, while they should also strive to prevent the e-beam from causing excessive heating to the deposited material. The values of the $2^{nd}$ set of calibration are discussed in supplementary information. The Fe nanostructures were fabricated on suitable substrates, such as Omniprobe transmission electron microscopy (TEM) sample holders, which are prepared using focused ion beam (FIB) milling, or on Si substrates coated with a 12 nm Pt thin film to enhance surface conductivity and prevent charge accumulation. A sputter coating process is used to deposit the ~12 nm conductive Pt layer, while an atomic force microscope (AFM) is used to measure its thickness as shown in supplementary information. The FEBID process is performed in a dual-beam microscope, their parameters such as an acceleration voltage from range (2-30) kV and a current (0.24 -5.5) nA has been optimized to achieve the highest Gr. The growth rate typically ranges from 10 to 30 nm/s. This method offers a versatile approach to creating complex iron-based nanostructures. The use of $Fe_2(CO)_9$ as a precursor allows for the deposition of iron-rich materials, which can be further optimized through post-deposition treatments like annealing. This technique simplifies the design and fabrication process for complex 3D nano printing of Fe-structures, enabling their application in various fields such as nanomagnetism and spintronics.

## Material characterization:

The printed material was further investigated for its chemical composition and crystallinity via diffraction pattern using aberration corrected transmission electron microscope (JEOL ARM 200), as shown in supplementary information.

## 3D-FEBID growth simulation

To accurately transfer a 3D nanostructure model into a real 3D deposit, several FEBID-specific factors must be considered. Firstly, the electron-induced dissociation process is non-local, meaning deposition occurs wherever secondary electrons (SEs) reach the substrate or deposit surface, provided that precursor material is available[32,64]. Typically, this happens near the primary beam impact zone (the intended deposition area); however, SEs can also be generated by backscattered electrons (BSEs) and forward-scattered electrons (FSEs)[64]. Secondly, the availability of precursor material, or adsorbate density, is influenced by local precursor consumption and its replenishment through diffusion, collectively referred to as the working regime. This interplay leads to growth-mode and deposit-shape-dependent proximity effects that dynamically evolve as the 3D structure develops[64–66]. Since beam movement is laterally controlled, this process shares conceptual similarities with other 3D printing techniques. Specifically, slicing the 3D model perpendicular to the z-axis (growth direction) to determine lateral beam positions at specific z-heights is a method also used in 3D-FEBID (Figure 2). For each slice, the lateral beam positions (xi, yi) and associated local dwell times must be carefully selected, as they are crucial for high-precision manufacturing. To achieve this, compensating for local precursor depletion using proximity correction may be necessary. This is accomplished through 3D growth simulations that account for the dynamic coverage conditions affecting shape formation, as described below. The exact values used for simulations are discussed in supplementary information.

## Steady-State 2D Numerical Simulation of the Temperature Profile

The thermal function calculates the heating resistance during 3D nano printing for each point in each structure's slices based on layer separation, connection Resistance, and total Branch Resistance[24,36,64,67,68].

### 1. Layer Separation:

This function calculates the 3D distance between the centre of a branch in the current layer and a connected branch in the previous layer. The distance includes both horizontal and vertical components:

$$\text{Layer separation} = \frac{\sqrt{||r_{current}-r_{below}||^2+\Delta z^2}}{1000}, \tag{6}$$

where:

- $r_{current}$ is the position vector of the branch center in the current layer.
- $r_{below}$ is the position vector of the branch center in the previous layer.
- $\Delta z$ is the vertical separation between the layers (in micrometers, hence the division by 1000 to convert to millimeters).

## 2. Connection Resistance:

For each branch in the current layer, the function calculates the resistance of the connection to each connected branch in the previous layer. This connection resistance is given by:

$$R_{connection} = R_{below} + \frac{SPL * layer\ separation}{branch\ lenght_{current} + SPL}, \tag{7}$$

where:

$R_{below}$ is the resistance of the connected branch in the previous layer, SPL is a constant width parameter, Branch $length_{current}$ is the length of the branch in the current layer.

## 3. Total Branch Resistance:

The total resistance for a branch in the current layer is calculated using the concept of resistances in parallel. If a branch connects to multiple branches in the previous layer, the total resistance $R_{total}$ for that branch is given by the reciprocal sum of the connection resistances:

$$\frac{1}{R_{total}} = \sum_j \frac{1}{R_{connection,j}}, \tag{8}$$

where j indexes the connections from the current branch to the branches in the previous layer.

If there is only one connection, $R_{total}$ is simply $R_{connection}$. If there are no connections, the resistance is set to zero.

**-TetMag Micromagnetic simulation:**

Micromagnetic simulations were performed using TetMag to investigate the magnetic configurations and domain-wall structures in the nanowires. The simulated magnetization distributions were used to support the interpretation of the electron holography results and to identify the energetically favourable magnetic states.